\PassOptionsToPackage{unicode}{hyperref}
\PassOptionsToPackage{hyphens}{url}
\PassOptionsToPackage{dvipsnames,svgnames,x11names}{xcolor}
\documentclass[
  american,
  10pt,
]{article}
\usepackage{xcolor}
\usepackage[margin=0.9in]{geometry}
\usepackage{amsmath,amssymb}
\usepackage{iftex}
\ifPDFTeX
  \usepackage[T1]{fontenc}
  \usepackage[utf8]{inputenc}
  \usepackage{textcomp} 
\else 
  \usepackage{unicode-math} 
  \defaultfontfeatures{Scale=MatchLowercase}
  \defaultfontfeatures[\rmfamily]{Ligatures=TeX,Scale=1}
\fi
\usepackage{lmodern}
\ifPDFTeX\else
\fi
\IfFileExists{upquote.sty}{\usepackage{upquote}}{}
\IfFileExists{microtype.sty}{
  \usepackage[]{microtype}
  \UseMicrotypeSet[protrusion]{basicmath} 
}{}
\makeatletter
\@ifundefined{KOMAClassName}{
  \IfFileExists{parskip.sty}{%
    \usepackage{parskip}
  }{
    \setlength{\parindent}{0pt}
    \setlength{\parskip}{6pt plus 2pt minus 1pt}}
}{
  \KOMAoptions{parskip=half}}
\makeatother
\usepackage{longtable,booktabs,array}
\usepackage{calc} 
\usepackage{etoolbox}
\makeatletter
\patchcmd\longtable{\par}{\if@noskipsec\mbox{}\fi\par}{}{}
\makeatother
\IfFileExists{footnotehyper.sty}{\usepackage{footnotehyper}}{\usepackage{footnote}}
\makesavenoteenv{longtable}
\usepackage{graphicx}
\makeatletter
\newsavebox\pandoc@box
\newcommand*\pandocbounded[1]{
  \sbox\pandoc@box{#1}%
  \Gscale@div\@tempa{\textheight}{\dimexpr\ht\pandoc@box+\dp\pandoc@box\relax}%
  \Gscale@div\@tempb{\linewidth}{\wd\pandoc@box}%
  \ifdim\@tempb\p@<\@tempa\p@\let\@tempa\@tempb\fi
  \ifdim\@tempa\p@<\p@\scalebox{\@tempa}{\usebox\pandoc@box}%
  \else\usebox{\pandoc@box}%
  \fi%
}
\def\fps@figure{htbp}
\makeatother
\ifLuaTeX
\usepackage[bidi=basic,shorthands=off,]{babel}
\else
\usepackage[bidi=default,shorthands=off,]{babel}
\fi
\ifLuaTeX
  \usepackage{selnolig} 
\fi
\providecommand{\tightlist}{%
  \setlength{\itemsep}{0pt}\setlength{\parskip}{0pt}}
\usepackage{bookmark}
\IfFileExists{xurl.sty}{\usepackage{xurl}}{} 
\hypersetup{
  pdftitle={EasyNanoDuo: gradient consensus for dual-objective protein design},
  pdflang={en-US},
  colorlinks=true,
  linkcolor={blue},
  filecolor={Maroon},
  citecolor={blue},
  urlcolor={blue},
  pdfcreator={LaTeX via pandoc}}

\title{EasyNanoDuo: gradient consensus for dual-objective protein design}
\author{
Yue Hu\textsuperscript{1,4,*},
Bin Huang\textsuperscript{2,\dag},
Junqing Wang\textsuperscript{1,\ddag},
and Yingchao Liu\textsuperscript{3,\P}\\
\smallskip
\textsuperscript{1}School of Bioengineering, Qilu University of Technology
(Shandong Academy of Sciences),\\ Jinan, Shandong, China\\
\textsuperscript{2}School of Life Sciences, Yunnan Normal University,
Kunming, Yunnan 650500, China\\
\textsuperscript{3}Shandong Provincial Hospital, Shandong First Medical
University, Jinan, Shandong, China\\
\textsuperscript{4}Kyiv College, Qilu University of Technology,
Jinan, Shandong 250300, China\\
\smallskip
\small
*huyue@qlu.edu.cn; \dag huangbin@ynnu.edu.cn\\
\ddag wangjunqing@qlu.edu.cn; \P yingchaoliu@email.sdu.edu.cn
}
\date{}

\begin{document}
\maketitle

\section{Abstract}\label{abstract}

Multi-objective optimization is central to protein design. A binder may
need to spare the wild-type form of a mutated target, recognize both the
human and the mouse form of its target, distinguish a phosphorylated
peptide from its unmodified form, bind one receptor conformation but not
another, or combine binding with agonism or antagonism. Random sampling
followed by filtering spends most of its budget far from such
compromises, and a single weighted score hides the weaker objective.
Here we present EasyNanoDuo, which extends our sequence-design engine
EasyNano to two objectives by gradient consensus. One sequence variable
is optimized; each objective is differentiated at the same logits, and
the masked gradients are merged into one update. Selection is kept
separate from optimization through an explicit acceptance rule. We
explored design tasks from six protein-design competitions and report
one case in detail and two others briefly. For KRAS G12D it produced
candidates with predicted mutation selectivity: 2 of 24 candidates were
accepted, and both kept a high score on the G12D peptide--MHC complex
and a low score on the wild-type complex across three prediction seeds.
Five-sample means from a separate AlphaFold 3 web-server evaluation
reproduced this separation. In two other tasks a single objective was
sufficient: designs made for the active receptor state alone gave 36
active-like candidates, 32 of which also passed an interface check, and
designs made for a phosphorylated peptide alone scored 0.776 against
0.304 on its unmodified form.

\section{Introduction}\label{introduction}

A designed protein is rarely judged by one property. A T-cell mimic
should recognize a mutated peptide and spare the wild-type one. An
antibody should bind a peptide only when it is phosphorylated. A
receptor agonist should bind the active conformation and not the
inactive one. Structure predictors such as AlphaFold 3 {[}1--5{]} and
generative design methods {[}6--14{]} have made candidate generation
fast, but design problems with several required properties remain
difficult, because the objectives compete and each candidate is
expensive to evaluate.

Two strategies are common. The first is to sample broadly and filter
afterwards. Random libraries, low-order mutagenesis and large generative
pools explore without direction, and most of what they produce lies far
from the compromise the designer wants (Fig. 1a). The second is to
combine the objectives into one weighted score and optimize that. The
approach is efficient, but the weight is fixed before optimization and a
strong objective can mask a weak one.

Gradient guidance addresses both problems when the objectives share a
differentiable variable. Each objective can then be evaluated at the
same point and the resulting gradients combined into one direction. The
combination is the crux. If one gradient is much larger than the other,
a plain weighted sum follows the larger one. Our sequence-design engine
EasyNano {[}15{]} already backpropagates a structural objective onto a
continuous sequence; here we extend it to two objectives.

We present EasyNanoDuo and examine design tasks from six protein-design
competitions whose 2026 problems informed this work: the Anthropic ×
Adaptyv Protein Design Competition {[}16{]}, the Changjiang Cup Global
AI Protein Design Challenge {[}17{]}, the Poreva Open {[}18{]}, the
Shanghai International Computational Biology Innovation Competition
{[}19{]}, the AI Drug Discovery Contest of the University of Science and
Technology of China {[}20{]} and the Tsinghua Protein Design Competition
{[}21{]}. These competitions supplied many design problems that specify
two properties at once. The problems take four forms: two properties
that must both hold (binding to human and mouse TNF), one property that
must hold while an unwanted one is suppressed (binding a mutant but not
the wild-type target), a property that depends on a condition (three
competitions asked for binders whose binding changes with pH
{[}16--18{]}), and a binding property with a second requirement such as
agonism or antagonism.

This paper makes three points. First, one sequence variable with merged
gradients is a simple and efficient way to handle such problems: it
needs neither a second model nor a scoring calibration between
objectives. Second, the acceptance rule that turns gradient steps into
candidates matters as much as the gradient, because a large score
difference can arise when both objectives lose predicted binding. Third,
two objectives are not always needed: when the desired state is well
defined, optimizing it alone can leave the unwanted state with a much
lower predicted score.

\section{Results}\label{results}

\subsection{EasyNanoDuo optimizes one sequence variable against two
objectives}\label{easynanoduo-optimizes-one-sequence-variable-against-two-objectives}

EasyNanoDuo describes a design as a matrix of logits \(X\) over the
editable positions and the 20 amino acids. A fixed mask \(M\) freezes
all other positions. Each objective \(k\) is a scalar loss \(L_k(X)\)
computed by a structure-prediction model from a continuous relaxation of
the sequence (Fig. 1b). For a binding objective the loss rewards
predicted contacts between the binder and its target; for a suppression
objective it rewards their absence.

The collector evaluates the objectives one after another at the same
logits and takes the masked gradient of each,

\[g_k = M \odot \nabla_X L_k(X).\]

The gradients are merged in one of two ways. The weighted mean

\[g_w = \frac{w_1 g_1 + w_2 g_2}{w_1 + w_2}\]

is the exact gradient of the weighted loss
\((w_1L_1+w_2L_2)/(w_1+w_2)\). The unit-norm mean

\[g_u = \frac{1}{w_1 + w_2}\left(w_1\frac{g_1}{\lVert g_1\rVert} + w_2\frac{g_2}{\lVert g_2\rVert}\right)\]

brings every objective to unit length first, so that the weights alone
set the priorities. The collector also returns the length of each
gradient and the angle between them, which shows whether the two
objectives pull in the same direction.

The merged gradient updates the logits. Hard sequences are then derived
from the updated logits and evaluated with AlphaFold 3 (AF3) on every
objective, and an acceptance rule selects among them (Fig. 1c). For a
property that must hold while an unwanted one is suppressed, a candidate
is accepted when the wanted score falls by no more than \(\varepsilon\),
the unwanted score falls by at least \(\delta\), and the unwanted score
falls below the wanted score by at least \(\gamma\):

\[\Delta S_{\mathrm{wanted}} \ge -\varepsilon, \qquad \Delta S_{\mathrm{unwanted}} \le -\delta, \qquad \Delta S_{\mathrm{unwanted}} \le \Delta S_{\mathrm{wanted}} - \gamma.\]

Here \(\Delta S\) is the change in AF3 interface ipTM relative to the
candidate's parent sequence. The rule prevents two failures: a candidate
that loses the wanted property, and a candidate that improves the
difference only because both scores fall.

\subsection{KRAS: predicted mutation-selective binders that keep the
mutated
target}\label{kras-predicted-mutation-selective-binders-that-keep-the-mutated-target}

The Anthropic × Adaptyv competition asked for a binder that recognizes
the KRAS G12D peptide--MHC complex and not the wild-type complex. We
designed a 247-residue single-chain T-cell receptor construct with two
objectives: retain predicted contact with the G12D peptide and lose
predicted contact with the wild-type peptide. Suppressing the wild-type
contact alone would be trivial, because a sequence that binds nothing
satisfies it. We therefore used the unit-norm merge with weights 4 and
1, so that retention of the G12D contact set the direction and wild-type
suppression modified it.

The final campaign used a 22-hour wall-clock budget and seven starting
structures, and evaluated 24 non-redundant candidates on both complexes.
Two passed the primary acceptance rule, and both kept their scores on
two additional seeds (Fig. 2c).

The two accepted candidates had the largest parent-relative improvements
in the G12D-minus-wild-type score difference, but they were not simply
the candidates with the largest absolute G12D-minus-wild-type separation
(Fig. 2a). Their G12D scores decreased slightly (\(-0.001\) and
\(-0.028\)) and their wild-type scores decreased more (\(-0.085\) and
\(-0.206\)). Across all 24 candidates, eight lowered both scores and
seven raised both; among the other 22 candidates, six lowered both and
seven raised both. Across all 24 candidates the median change was
\(-0.050\) for G12D and \(+0.115\) for wild-type, and the two changes
were only weakly correlated (Spearman \(\rho = 0.32\), two-sided
\(P=0.125\)), so the difference between the scores cannot be inferred
from either one alone.

The two candidates were then evaluated on three prediction seeds, each
time against their own parent (Fig. 2b). KRAS binder KR-1 scored 0.892
on the G12D complex in all three evaluations, with wild-type scores of
0.352, 0.419 and 0.331. KRAS binder KR-2 scored 0.868, 0.881 and 0.886
on G12D and 0.494, 0.498 and 0.365 on wild-type. These values are
medians over five samples per seed. Both kept a G12D score above 0.86
and a wild-type score below 0.50.

As a separate runtime check, we submitted the two binders and their
respective parents to the AF3 web server and averaged five samples from
each job (Fig. 2d). KR-1 scored 0.896 on G12D and 0.382 on wild-type,
compared with 0.900 and 0.552 for its parent; the changes were
\(-0.004\) and \(-0.170\). KR-2 scored 0.890 and 0.384, compared with
0.898 and 0.732 for its parent; the changes were \(-0.008\) and
\(-0.348\). Both therefore retained G12D scoring within 0.01 of their
parents and lowered wild-type scoring by more than 0.15 on the web
server. Absolute wild-type scores were not interchangeable between local
and web-server predictions, most notably for KR-1 and its parent, but
the within-setting parent--candidate contrasts preserved the direction
and the score-based acceptance decision.

\subsection{One objective can be
enough}\label{one-objective-can-be-enough}

Two of our design tasks specify two properties but do not need two
objectives in the gradient, because optimizing the wanted property alone
leaves the unwanted one behind.

The first is the GLP-1R agonist task. We designed peptide--linker--VHH
fusion proteins for the active conformation of the receptor. We then
checked the 60 designs against two conditions: all five structure models
of a design must show the active receptor state, and the peptide must
form an interface with the VHH. Thirty-six designs were active-like in
all five models, 32 also passed the interface condition, and 20 were
selected (Fig. 3b).

The second is a phospho-specific binder. We designed 30 candidates for a
peptide carrying a phosphorylated threonine at position 217 of the tau
protein. The two best candidates were also evaluated on the unmodified
peptide. Candidate C02 scored 0.776 on the phosphorylated peptide and
0.304 on the unmodified peptide, and candidate C20 scored 0.644 and
0.330 (Fig. 3a). The interface-scored aligned error (ipSAE) showed the
same contrast, 0.38 against 0.01 for C02 and 0.14 against 0.01 for C20.
Optimizing the phosphorylated peptide alone was thus sufficient to
obtain a large predicted preference for it.

\section{Discussion}\label{discussion}

EasyNanoDuo addresses dual-objective design problems with a small change
to gradient-based sequence design. Instead of training a second model or
calibrating two scoring functions, it evaluates every objective at the
same sequence variable and merges the gradients. The merge gives the
designer two explicit controls: the priority of each objective and the
choice between a gradient-weighted and an equal-length combination. The
resulting candidates, together with the acceptance rule, produced
candidates with predicted mutation selectivity that kept their scores on
three prediction seeds.

The KRAS campaign shows that the merged gradient proposes candidates and
that the acceptance rule decides. The gradient was weighted four to one
toward the mutated target, and most of the 24 evaluated candidates
stayed close to their parent on that target (median change \(-0.050\)).
The wild-type score, however, rose for 15 of the 24 candidates, and only
two candidates lowered the wild-type score while keeping the
mutated-target score. Some candidates with large absolute score
differences achieved them by losing predicted binding to both complexes,
while the two accepted candidates improved the parent-relative
difference without sacrificing G12D. A rule that requires the wanted
property to be retained is therefore not a safeguard added after
optimization; it is the step that makes the result specific.

The same campaign gives two practical rules. The first is that a score
from one prediction seed is not sufficient evidence: both accepted
candidates were therefore retested on two additional seeds with
same-seed parent baselines. The second is that the gradient merge cannot
replace the acceptance rule when the objectives conflict. The unit-norm
mean removes differences in gradient length, but it does not change the
direction of a gradient that points against the other objective. The
web-server check supports the two accepted candidates but also shows
that absolute ipTM values are not portable between local and server
configurations: absolute wild-type scores differed between the two
settings for both binders and parents, whereas the within-setting
parent--candidate contrasts preserved the score-based conclusion.

The collector's diagnostic, the cosine between the two gradients,
indicates in advance whether two objectives can be optimized together.
In a cross-species design that we do not report here, the structure of
one of the two orthologs was a model rather than a determined structure.
The two gradients pointed in opposite directions in a large share of the
optimization steps, one of them was much shorter than the other, and no
candidate satisfied both species. The lesson is that EasyNanoDuo needs a
reliable structural reference for every objective. When the diagnostic
shows persistent conflict, the right response is to improve the starting
structures rather than to adjust the weights.

Two further observations come from design runs that are not part of this
paper. In a receptor campaign, scores obtained on a target fragment fell
for most designs when the full receptor was evaluated. In a comparison
of two chemical states of one target, a fast surrogate ranked the states
in the opposite order to a complete structure prediction. Both cases
argue for evaluating final candidates on the construct and with the
predictor configuration that will be used to judge them, and for
treating scores from fragments or surrogates only as a pre-screen.

The GLP-1R and phospho-peptide results show that not every two-property
problem needs two objectives. When the wanted state is structurally well
defined, a single objective can produce a large margin over the unwanted
state, and a check after design is enough. The check should be defined
in terms of the property rather than the score. In the GLP-1R run, 15 of
the 20 selected designs would not have been chosen by score rank alone,
because rank favours a high interface score and the task required the
active receptor state. These examples do not imply that a single
objective will always suffice; a condition such as pH-dependent release
still requires an explicit model of the two conditions.

We are a computational team, and all results reported here are
structure-prediction measurements. The competitions test selected
designs experimentally and publish the measurements; these data were not
available when this manuscript was prepared. The reported evidence has
three strengths that do not depend on experimental data: every accepted
candidate was compared with its own parent, the KRAS candidates were
confirmed on three prediction seeds and on the AF3 web server, and the
final-campaign scores and acceptance decisions can be recomputed from
the released numeric case table. The formulation applies to design problems in
which two objectives can be scored on one sequence variable, including
cross-species antibodies, enzymes that must spare a related substrate
and binders that distinguish modified from unmodified proteins.
Extending the released collector to more than two objectives and
validating that extension remains future work. A systematic comparison
of random sampling, a weighted score and EasyNanoDuo at equal evaluation
budgets, together with experimental tests of binding and specificity, is
the natural next step.

\section{Methods}\label{methods}

\subsection{Design tasks}\label{design-tasks}

Design tasks were taken from six competitions {[}16--21{]}. The KRAS
G12D and GLP-1R tasks were part of the Anthropic × Adaptyv Protein
Design Competition, and the phospho-peptide task was run alongside it.
The analyses reported here concern the cases described in Results.

\subsection{Gradient consensus}\label{gradient-consensus}

EasyNano represents a design as logits over the editable positions
{[}15{]}. In EasyNanoDuo each objective is the distogram-based loss of
EasyNano, evaluated on a soft sequence relaxation of the logits with a
temperature that decreases from 1 to its minimum value over the
optimization. The collector (\texttt{easynano\_duo/dual\_gradient.py})
evaluates the objectives in turn, forms \(g_k = M \odot \nabla_X L_k\)
and merges the gradients by the weighted or the unit-norm mean. The
released collector implements the two-objective form used in this work;
the same update can in principle be extended to more objectives. It
verifies that the logits are unchanged between evaluations and rejects
non-finite losses and gradients. The merged gradient updates the logits
with Adam (learning rate 0.06, 8 steps per branch). Hard sequences were
proposed from the merged gradient, screened for sequence diversity and
evaluated on both objectives.

For KRAS the G12D objective was the negative log-probability of
predicted contacts between the binder and the G12D peptide, and the
wild-type objective was the negative log-probability of the absence of
such contacts with the wild-type peptide. Both objectives included
priors that keep the fold and the interface geometry of the parent. The
weights were 4 (G12D) and 1 (wild-type) with the unit-norm merge. The
gradient calculation, the merge rules and the acceptance rule are those
given in the Results.

\subsection{Candidate evaluation}\label{candidate-evaluation}

Hard sequences were evaluated with AF3. KRAS candidates were scored with
a local AF3 installation and separately on the AF3 web server. Local
scoring used float32, 10 recycling iterations, up to 1,024 MSA rows and
five diffusion samples per seed. The primary G12D and wild-type seeds
were 757896963 and 1253762955, respectively; confirmation used seeds
610112 and 610113 for both targets, with same-seed parent evaluations.
The reported score is the interface chain-pair ipTM between the binder
and the peptide; it is not the global ipTM of the complex. Each local
job generated five samples with a fixed seed, and the reported per-seed
value is their median. The five samples are not independent replicates.
Web-server jobs also generated five samples, and their reported value is
the arithmetic mean of the five chain-pair scores. Each candidate was
compared with its own parent evaluated under the same setting. The KRAS
complexes were four-chain peptide--MHC assemblies containing HLA,
\(\beta_2\)-microglobulin, peptide and a 247-residue single-chain T-cell
receptor construct, with either the G12D or the wild-type peptide. For
GLP-1R the target was the full-length receptor in the active
conformation and the designs were peptide--linker--VHH fusions,
evaluated with 300 models (five per design). The phospho-peptide binders
were designed with a fixed-coordinate procedure that will be described
separately and evaluated on the phosphorylated and the unmodified tau
peptide; ipSAE was computed with the Dunbrack laboratory script
{[}22{]}.

\subsection{Acceptance rules}\label{acceptance-rules}

For KRAS the rule used \(\varepsilon = 0.03\), \(\delta = 0.03\) and
\(\gamma = 0.04\) in ipTM units. A candidate also had to keep the binder
confidence within 5 pLDDT units of its parent, show no severe clash in
at least three of five samples, and keep the G12D binding pose within 3
Å of the starting pose. Confirmation repeated the evaluation on seeds
610112 and 610113 with a same-seed evaluation of the parent. For GLP-1R
a design passed the gate when all five models showed the active receptor
state and the peptide--VHH interface met the confidence threshold used
in the run.

\subsection{Statistics}\label{statistics}

For the 24 final-campaign candidates, the association between changes in
G12D and wild-type scores was calculated with Spearman's rank
correlation; the coefficient was 0.32 with a two-sided \(P\) value of
0.125. This is a descriptive analysis of one candidate set, not evidence
of independent biological replication. No other inferential statistical
tests are reported.

\subsection{Data and code
availability}\label{data-and-code-availability}

The dual-objective gradient collector, unit tests, KRAS numeric score
tables, sequences of KR-1 and KR-2 and their immediate parents, AF3
web-server input files, and scripts for validation and plotting are
available at \url{https://github.com/YueHuLab/EasyNanoDuo} under the MIT
licence. The primary table contains scores for all 24 evaluated
candidates; sequences of the other 22 candidates are not disclosed in
this version. Table 2 lists the sequences of the two reported binders.
The GLP-1R and phospho-peptide design sequences are not disclosed and
are available from the corresponding author on reasonable request.

\section{References}\label{references}

\begin{enumerate}
\def\labelenumi{\arabic{enumi}.}
\tightlist
\item
  Abramson, J. et al.~Accurate structure prediction of biomolecular
  interactions with AlphaFold 3. \emph{Nature} \textbf{630}, 493--500
  (2024).
\item
  Jumper, J. et al.~Highly accurate protein structure prediction with
  AlphaFold. \emph{Nature} \textbf{596}, 583--589 (2021).
\item
  Evans, R. et al.~Protein complex prediction with AlphaFold-Multimer.
  \emph{Preprint at bioRxiv} doi:10.1101/2021.10.04.463034 (2021).
\item
  Baek, M. et al.~Accurate prediction of protein structures and
  interactions using a three-track neural network. \emph{Science}
  \textbf{373}, 871--876 (2021).
\item
  Krishna, R. et al.~Generalized biomolecular modeling and design with
  RoseTTAFold All-Atom. \emph{Nature} \textbf{630}, 627--636 (2024).
\item
  Watson, J. L. et al.~De novo design of protein structure and function
  with RFdiffusion. \emph{Nature} \textbf{620}, 1089--1100 (2023).
\item
  Dauparas, J. et al.~Robust deep learning-based protein sequence design
  using ProteinMPNN. \emph{Science} \textbf{378}, 49--56 (2022).
\item
  Dauparas, J. et al.~Atomic context-conditioned protein sequence design
  using LigandMPNN. \emph{Nature Methods} \textbf{22}, 717--723 (2025).
\item
  Cao, L. et al.~Design of protein-binding proteins from the target
  structure alone. \emph{Nature} \textbf{605}, 551--560 (2022).
\item
  Bennett, N. R. et al.~Improving de novo protein binder design with
  deep learning. \emph{Nature Communications} \textbf{14}, 2625 (2023).
\item
  Ingraham, J. B. et al.~Illuminating protein space with a programmable
  generative model. \emph{Nature} \textbf{623}, 1070--1078 (2023).
\item
  Lin, Z. et al.~Evolutionary-scale prediction of atomic-level protein
  structure with a language model. \emph{Science} \textbf{379},
  1123--1130 (2023).
\item
  Hie, B. L. et al.~Efficient evolution of human antibodies from general
  protein language models. \emph{Nature Biotechnology} \textbf{42},
  275--283 (2024).
\item
  Muyldermans, S. Nanobodies: natural single-domain antibodies.
  \emph{Annual Review of Biochemistry} \textbf{82}, 775--797 (2013).
\item
  Hu, Y., Cheng, W., Wang, J. \& Liu, Y. EasyNano: rapid
  epitope-targeted nanobody CDR design via differentiable distogram
  optimization with ESMFold2. \emph{Preprint at arXiv}
  https://arxiv.org/abs/2606.12772 (2026).
\item
  Anthropic × Adaptyv. Protein Design Competition 2026.
  https://proteinbase.com/competitions/anthropic-adaptyv-2026
\item
  Changjiang Cup 2026 Global AI Protein Design Challenge.
  https://aiprotein.sjtu.edu.cn
\item
  Poreva Open 2026. https://porevaopen.megalaxylab.com
\item
  2026 Shanghai International Computational Biology Innovation
  Competition. \url{https://www.bioshanghaiweek.com/2026/SICBC}
\item
  AI Drug Discovery Contest 2026. University of Science and Technology
  of China and Anhui Medical University. https://ustc.spectra.org.cn
\item
  Protein Design Competition 2026. Tsinghua University.
  \url{https://www.fbs.frcbs.tsinghua.edu.cn/competition/PDC2026}
\item
  Dunbrack Laboratory. ipSAE: interface predicted aligned error.
  https://github.com/DunbrackLab/ipSAE (2024).
\end{enumerate}

\section{Acknowledgements}\label{acknowledgements}

We thank the organizers of the six competitions whose design tasks
provided the cases analysed here.

\begingroup
\small
\setlength{\tabcolsep}{4pt}

\textbf{Table 1 \textbar{} EasyNanoDuo design results.} ipTM, interface
predicted template-modelling score.

\begin{longtable}[]{@{}
  >{\raggedright\arraybackslash}p{(\linewidth - 8\tabcolsep) * \real{0.1803}}
  >{\raggedright\arraybackslash}p{(\linewidth - 8\tabcolsep) * \real{0.2131}}
  >{\raggedleft\arraybackslash}p{(\linewidth - 8\tabcolsep) * \real{0.0820}}
  >{\raggedleft\arraybackslash}p{(\linewidth - 8\tabcolsep) * \real{0.0820}}
  >{\raggedright\arraybackslash}p{(\linewidth - 8\tabcolsep) * \real{0.4426}}@{}}
\toprule\noalign{}
\begin{minipage}[b]{\linewidth}\raggedright
Design task
\end{minipage} & \begin{minipage}[b]{\linewidth}\raggedright
Objectives in the gradient
\end{minipage} & \begin{minipage}[b]{\linewidth}\raggedleft
Evaluated
\end{minipage} & \begin{minipage}[b]{\linewidth}\raggedleft
Reported
\end{minipage} & \begin{minipage}[b]{\linewidth}\raggedright
Result
\end{minipage} \\
\midrule\noalign{}
\endhead
\bottomrule\noalign{}
\endlastfoot
KRAS G12D / wild-type pMHC & 2: retain G12D, suppress wild-type & 24 & 2
& Three-seed medians: G12D 0.868--0.892; wild-type 0.331--0.498 \\
GLP-1R agonist & 1: active receptor state & 60 & 20 & 36 active-like; 32
also passed the interface check \\
Tau phospho-peptide pT217 & 1: phosphorylated peptide & 30 & 2 & ipTM
0.776 against 0.304 (unmodified) \\
\end{longtable}

\endgroup

\medskip

\textbf{Table 2 \textbar{} Sequences of the two KRAS binders.} Primary
local ipTM values (five-sample medians) are given as G12D / wild-type.
Residues are grouped in blocks of ten, six blocks per line. The parent
sequences and AF3 input files are provided in the repository.

\textbf{KRAS binder KR-1} (247 amino acids; primary ipTM 0.892 / 0.352)

\begin{verbatim}
AQKVTQAQTE ISVVEKEDVT LDCVYETRDT AYYLFWYKQP PSGELVFLIR QPWWKEQNEI
SGRYSWNFQK STSSFNFTIT ASQVVDSAVY FCAMSVASDD GIPQFTFGKG TKLSVIPGGG
GSGGGGSGGG GSNAGVTQTP KFRVLKTGQS MTLLCAQDMN HEYMYWYRQD PGMGLRLIHY
SVGEGTTAKG EVPDGYNVSR LKKQNFLLGL ESAAPSQTSV YFCAIKPGPG QHNSALHFGN
GTRLTVT
\end{verbatim}

\textbf{KRAS binder KR-2} (247 amino acids; primary ipTM 0.868 / 0.494)

\begin{verbatim}
AQKVTQAQTE ISVVEKEDVT LDCVYETRDT AYYLFWYKQP PSGELVFLIR QPWFKEQNEI
SGRYSWNFQK STSSFNFTIT ASQVVDSAVY FCAMSVPSDD GIPQFTFGKG TKLSVIPGGG
GSGGGGSGGG GSNAGVTQTP KFRVLKTGQS MTLLCAQDMN HEYMYWYRQD PGMGLRLIHY
SVGEYTTAKG EVPDGYNVSR LKKQNFLLGL ESAAPSQTSV YFCAIKPGPG QHNSPLHFGN
GTRLTVT
\end{verbatim}

\clearpage

\section{Figure legends}\label{figure-legends}

\textbf{Fig. 1 \textbar{} The EasyNanoDuo method.} \textbf{a}, Random
sampling (grey) spreads over the space of two objectives, whereas
gradient consensus (blue) moves toward the Pareto front (dashed).
Schematic. \textbf{b}, Each objective is evaluated at the same sequence
variable, and the two gradients are merged into one update. \textbf{c},
The acceptance rule for a wanted property with an unwanted one. A
candidate is accepted when the wanted score falls by no more than
\(\varepsilon\), the unwanted score falls by at least \(\delta\), and
the unwanted score falls below the wanted score by at least \(\gamma\).

\textbf{Fig. 2 \textbar{} Predicted mutation-selective binders for KRAS
G12D.} \textbf{a}, Parent-relative changes in G12D and wild-type
interface ipTM for the 24 candidates of the final campaign. The diagonal
marks equal changes; the acceptance region additionally requires a G12D
change of at least \(-0.03\) and a wild-type change of at most
\(-0.03\). Stars, the two accepted candidates. \textbf{b}, Interface
ipTM of the two accepted candidates on three prediction seeds; each
value is the median of five samples. \textbf{c}, Outcome funnel for the
final campaign: 224 hard sequences proposed, 24 non-redundant candidates
evaluated on both targets, two primary hits and two candidates stable on
two additional seeds. Proposal and evaluation stages have different
denominators and are shown as counts rather than a rate. \textbf{d}, AF3
web-server evaluation of KR-1, KR-2 and their respective parents in a
separate runtime setting; points are means of five samples, and
connecting lines show parent--candidate pairs.

\textbf{Fig. 3 \textbar{} Cases in which one objective was sufficient.}
\textbf{a}, Interface ipTM of 30 binders designed for a phosphorylated
tau peptide (left) and of the two best candidates on the unmodified
peptide (right). \textbf{b}, GLP-1R designs at each step of the
active-state gate.

\clearpage
\begin{figure}[p]
\centering
\includegraphics[width=\textwidth]{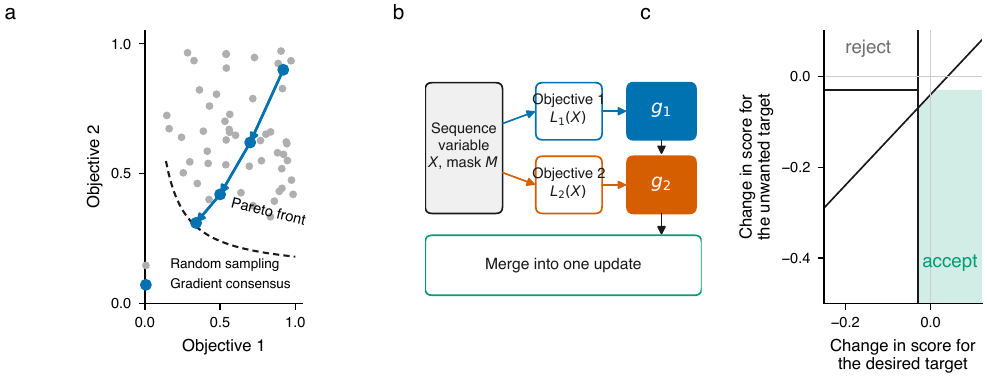}
\end{figure}
\begin{figure}[p]
\centering
\includegraphics[width=\textwidth]{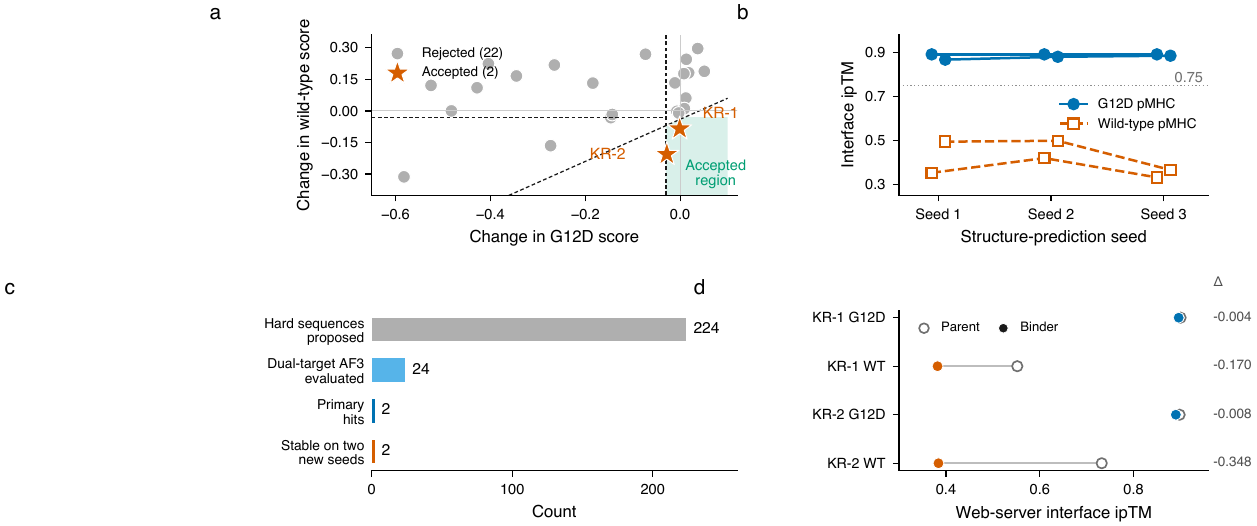}
\end{figure}
\begin{figure}[p]
\centering
\includegraphics[width=\textwidth]{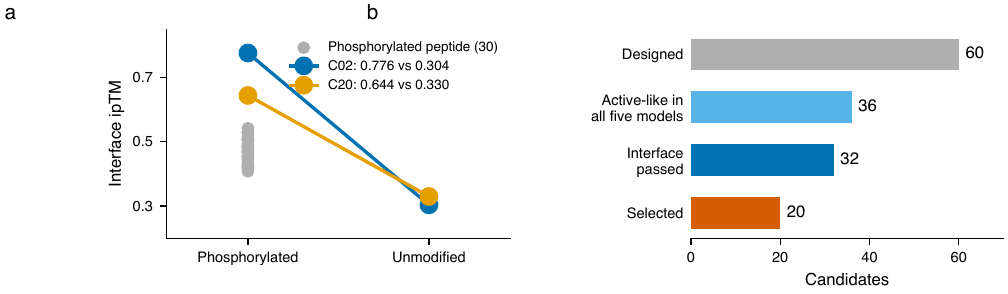}
\end{figure}

\end{document}